\documentclass[11pt]{article}
\usepackage[letterpaper,margin=1in]{geometry}
\usepackage[T1]{fontenc}
\usepackage{lmodern,amsmath,amssymb,amsthm,booktabs,microtype,enumitem,array}
\usepackage[hidelinks]{hyperref}

\newtheorem{theorem}{Theorem}[section]
\newtheorem{lemma}[theorem]{Lemma}
\newtheorem{proposition}[theorem]{Proposition}
\newtheorem{corollary}[theorem]{Corollary}

\theoremstyle{definition}

\newtheorem{example}[theorem]{Example}
\newtheorem{problem}[theorem]{Problem}
\theoremstyle{remark}
\newtheorem{remark}[theorem]{Remark}
\newtheorem*{remark*}{Remark}

\newcommand{\PS}{\mathsf{PSPACE}}
\newcommand{\Ptime}{\mathsf{P}}
\newcommand{\BPP}{\mathsf{BPP}}
\newcommand{\PP}{\mathsf{PP}}
\newcommand{\MA}{\mathsf{MA}}
\newcommand{\NP}{\mathsf{NP}}

\newcommand{\F}{\mathbb F}
\newcommand{\FP}{\mathbb F}
\newcommand{\E}{\mathbb E}
\newcommand{\eps}{\varepsilon}
\newcommand{\sgn}{\operatorname{sgn}}

\hypersetup{pdftitle={The complexity of causal distance between randomized computations},pdfauthor={Sebastian Ben Daniel}}
\title{The complexity of causal distance\\ between randomized computations}
\author{Sebastian Ben Daniel\\ \small Ben-Gurion University of the Negev\\ \small\texttt{sebastia@post.bgu.ac.il}}
\date{7 December 2026}
\begin{document}
\maketitle
\begin{abstract}
Couple two runs on the same fair coins so that, before each coin arrives, the second run either copies it or flips it, using only what both runs have shown so far. The causal distance between two programs is the least probability that their outputs then differ; it is Hamming distance minimized over automorphisms of the complete binary tree. We show that for every fixed $\gamma<1/2$, deciding whether the distance is $0$ or at least $\gamma$ is $\mathsf{PSPACE}$-complete for exactly balanced programs given as sparse polynomials over $\mathbb F_2$ of degree $O(\log^*N)$, and that the gap $1/N$ is $\mathsf{PSPACE}$-complete for decision trees of logarithmic depth. The value of any fixed-schedule public-coin protocol is an affine function of the distance between two explicit balanced programs. As consequences, exact distance is polynomial for programs that read the coins once in time order and $\mathsf{PSPACE}$-complete at a fixed interior gap for programs that read them twice, or that read a logarithmic selector early. Reading them once in reverse time order already makes $0$ versus any fixed $\gamma<1/2$ $\mathsf{PSPACE}$-complete, and even when distance $0$ is promised, choosing the first move of an optimal coupling is $\mathsf{PSPACE}$-complete. For stochastic satisfiability the identity is exact: $d=\frac12-\frac v4$. Repeating the address construction twice shows that distinguishing $d=0$ from $d\ge\frac12-\frac\lambda N$ is $\mathsf{PSPACE}$-complete for balanced circuits for every $\lambda>\frac12$, while a randomized polynomial-time test is known at $\frac12-\frac1{256N}$. The proofs use a public-coin protocol whose accepting transcripts are affine for every public tape, so that two tapes can carry additive shares of the prover's messages.
\end{abstract}

\tableofcontents

\section{Introduction}\label{sec:intro}

A \emph{causal coupling} of two runs on fair bits decides, before each bit arrives, whether the second tape copies it or flips it, using only what the two tapes have shown so far. For programs $F,G$ on $N$ ordered fair bits the \emph{causal distance} $d(F,G)$ is the least probability, over causal couplings, that the two outputs differ. It is Hamming distance minimized over automorphisms of the complete binary tree of depth $N$, and $d=0$ is isomorphism of the two labelled trees. The overview~\cite{OV} explains where the distance comes from and why it is a useful way to compare randomized computations. This paper is about the complexity of computing it.

For explicit tables, or for programs that read the bits in time order, the distance is computed by a straight-or-crossed recursion over pairs of states (Lemma~\ref{lem:basic}). For succinct programs it is $\PS$-complete, and the question is which representations and which gaps keep it hard. We prove the following.

\begin{itemize}[leftmargin=1.2em]
\item \textbf{Hardness at a fixed gap and at gap $1/N$} (Theorem~\ref{thm:main}). For every fixed $\gamma<1/2$, distinguishing $d=0$ from $d\ge\gamma$ is $\PS$-complete for exactly balanced Boolean programs given as sparse polynomials over $\F_2$ of degree $O(\log^*N)$. For explicit decision trees of logarithmic depth, distinguishing $d=0$ from $d\ge1/N$ is $\PS$-complete.
\item \textbf{A value compiler} (Theorem~\ref{thm:vc}). The value $v$ of any fixed-schedule public-coin protocol with a polynomial-size verdict circuit is an affine function, $d=\frac14-bv$, of the distance between two explicit balanced programs. The consequences (Corollaries~\ref{cor:passes}--\ref{cor:forget}) separate one pass from two passes, and reading a logarithmic selector early from reading it in time.
\item \textbf{Reversing the read order} (Theorem~\ref{thm:reverse}). Exact distance is polynomial for explicit OBDDs that read in time order. For OBDDs that read in reverse time order, distinguishing $d=0$ from $d\ge\gamma$ is $\PS$-complete for every fixed $\gamma<\frac12$, and even when $d=0$ is promised, deciding whether an optimal coupling copies or flips the first bit is $\PS$-complete. At logarithmic width the exact distance is polynomial (Proposition~\ref{prop:rev-obdd-log}).
\item \textbf{An exact identity for stochastic satisfiability} (Theorem~\ref{thm:ssat}). For a stochastic 3-CNF with a power-of-two number of clauses and value $v$ there are balanced decision trees of logarithmic depth with $d=\frac12-\frac v4$. This gives $\PS$-completeness at a fixed interior gap around $1/4$ and makes visible how the order of moves enters the distance.
\item \textbf{Distance near one half} (Theorem~\ref{thm:half}). For every fixed $\lambda>\frac12$, distinguishing $d=0$ from $d\ge\frac12-\frac\lambda N$ is $\PS$-complete for balanced circuits on $N$ bits. A randomized polynomial-time test is known at $\frac12-\frac1{256N}$~\cite{QUAD}, so the deficit at which the problem becomes hard is of order $1/N$.
\item \textbf{Two versus three prover bits} (Theorem~\ref{thm:width}). For online games whose public tape selects one parity check, checks on two prover bits put the inverse-polynomial-gap problem in promise-$\mathsf{coNP}$, while three bits give $\PS$-completeness.
\end{itemize}

The hardness proofs share two ingredients. The \emph{address lemma} (Lemma~\ref{lem:address}) turns agreement of colours into Boolean distance at an exact rate: if each program outputs the suffix bit addressed by its colour, then $d=\frac12(1-p^*)$ with $p^*$ the best probability of equal colours. And couplings encode provers: at a prover position the flip $X_i\oplus Y_i$ is the prover's bit, chosen from the past, while at a Nature position the coupling copies the fresh bit. With additive shares, each program can evaluate its share of an affine check on its own tape.

\paragraph{Related papers.} The overview~\cite{OV} places these results in a larger map and proves the complexity of size-bounded couplings. Quadratic programs, where the zero test is polynomial and the distance has an FPTAS, are treated in~\cite{QUAD}; cubic programs, where the zero test is $\PS$-complete at bounded occurrence and every fixed gap is polynomial, in~\cite{CUB}. Ranks, cut distances, counting classes and the query model are in~\cite{RANK}, and memory in~\cite{MEM}. The hardness theorems are applied to Markovian couplings of Markov chains in~\cite{MC} and to robust pricing of an exchange option in~\cite{EX}.

\section{Setting and two basic lemmas}\label{sec:setting}

A tape $X=(X_1,\dots,X_N)$ consists of independent fair bits, $X_i$ arriving at time $i$. A \emph{causal coupling} produces a second tape by
\[
 Y_i=X_i\oplus e_i(X_{<i}),
\]
with arbitrary functions $e_i$. (Since $Y_{<i}$ is a function of $X_{<i}$, letting $e_i$ also read $Y_{<i}$ changes nothing.) This is the dyadic case of Vershik and Zatitskiy's combinatorial theory of filtrations~\cite{VZ}. For functions $F,G$ on $\{0,1\}^N$ with values in a common finite set, put
\[
 d(F,G)=\min_e \Pr[F(X)\ne G(Y)].
\]

\begin{lemma}\label{lem:basic}
\begin{enumerate}[nosep,label=(\alph*)]
\item The maps $X\mapsto Y$ are exactly the automorphisms of the complete rooted binary tree of depth $N$; each preserves the uniform distribution.
\item A randomized coupling, in which $e_i$ also reads private coins independent of $X$, is a mixture of deterministic couplings and achieves no smaller value.
\item For prefixes $u,u'$ of length $i$ let $c(u,u')$ be the least number of disagreeing leaf pairs over automorphisms between the subtrees below $u$ and $u'$. Then $c(u,u')=[F(u)\neq G(u')]$ at $i=N$, and for $i<N$
\[
 c(u,u')=\min\{c(u0,u'0)+c(u1,u'1),\ c(u0,u'1)+c(u1,u'0)\}.
\]
Moreover $d(F,G)=2^{-N}c(\emptyset,\emptyset)$.
\end{enumerate}
\end{lemma}
\begin{proof}
(a) Choosing $e_i(u)$ for every prefix $u$ is choosing, at the node $u$, whether to exchange its two children. Every automorphism of the tree is such a choice, and each such map is a bijection of leaves. (b) Fix the private coins; the inner probability is that of a deterministic coupling, and an average is at least the minimum. (c) An automorphism mapping $u$ to $u'$ either keeps or exchanges the children, then acts independently on the two pairs of subtrees. Each leaf has probability $2^{-N}$.
\end{proof}

The recursion in (c) evaluated depth first uses $N$ levels of recursion and $O(N)$-bit counts. It runs in polynomial space whenever $F$ and $G$ can be evaluated in polynomial space, and in time $O(NW_FW_G)$ on ordered branching programs of widths $W_F,W_G$ that read the tape in time order. Such a program is a dag for the truth-table tree, and for trees given by dags, and more generally by linear straight-line tree grammars, the zero test $d=0$ is isomorphism of unordered trees, which Lohrey, Maneth and Peternek decide in polynomial time~\cite{LMP}. The recursion adds the exact distance.

The next lemma is used in every reduction below. It converts agreement of colours into Boolean distance at an exact rate.

\begin{lemma}[Address lemma]\label{lem:address}
Let $n<N$ and $K=N-n$. Let $a,b:\{0,1\}^n\to[K]$ be any functions (``colours'') and define
\[
 F(x)=x_{n+a(x_{\le n})},\qquad G(y)=y_{n+b(y_{\le n})}.
\]
Then $F$ and $G$ are exactly balanced and
\[
 d(F,G)=\tfrac12\bigl(1-p^*\bigr),\qquad p^*=\max_{e}\Pr[a(X_{\le n})=b(Y_{\le n})],
\]
the maximum over causal couplings of the first $n$ bits.
\end{lemma}
\begin{proof}
Balance holds because the output is a suffix bit at an address fixed before the suffix starts. Fix any coupling and condition on $(X_{\le n},Y_{\le n})$; this fixes the addresses $\alpha=n+a(X_{\le n})$ and $\beta=n+b(Y_{\le n})$. If $\alpha<\beta$, then $Y_\beta=X_\beta\oplus e_\beta(X_{<\beta})$ and $X_\beta$ is uniform and independent of $X_{<\beta}$, which determines $X_\alpha$. Hence $\Pr[X_\alpha=Y_\beta\mid X_{<\beta}]=1/2$. If $\alpha>\beta$, then $X_\alpha$ is independent of $X_{<\alpha}$, which determines $Y_\beta$; again the conditional agreement is $1/2$. So the conditional disagreement is exactly $1/2$ on unequal addresses and at least $0$ on equal ones, and $d\ge\frac12(1-p^*)$. Conversely run an optimal coupling of the first $n$ bits and the identity on the suffix. Equal addresses then give equal outputs, and unequal addresses give two distinct independent fair bits, which disagree with probability $1/2$.
\end{proof}

Colour sets that are not of the form $[K]$ are handled by fixing an injection into $[K]$; the suffix has one bit per possible colour, in the same fixed order on both sides.

\section{The hardness theorem}\label{sec:hardness}

\begin{theorem}\label{thm:main}
\begin{enumerate}[nosep,label=(\roman*)]
\item Fix $0<\gamma<1/2$. Distinguishing $d=0$ from $d\ge\gamma$ is $\PS$-complete for pairs of exactly balanced Boolean functions given as multilinear polynomials over $\F_2$ with polynomially many monomials and degree $O_\gamma(\log^*(N+4))$. In particular it is $\PS$-complete for polynomial-size $\mathsf{AC}^0[2]$ circuits.
\item Distinguishing $d=0$ from $d\ge1/N$ is $\PS$-complete for explicit polynomial-size decision trees of depth $O(\log N)$.
\end{enumerate}
Here $N$ is the tape length, assumed polynomial in the encoding length.
\end{theorem}

Membership is Lemma~\ref{lem:basic}(c). Sections~\ref{sec:protocol}--\ref{sec:poly} prove hardness by a reduction from true quantified Boolean formulas (TQBF). The reduction goes through a public-coin protocol in which, for each fixed public tape, the accepting prover transcripts are the solutions of affine equations; the two tapes then carry additive shares of the prover's messages, and each program can evaluate its own share of every check.

\section{A protocol whose checks are affine}\label{sec:protocol}

\subsection{The arithmetized formula}
Start from a prenex formula $\Phi=Q_1x_1\cdots Q_nx_n\,\psi$. Convert $\psi$ to 3-CNF by introducing existential gate variables, innermost, one per gate of $\psi$, with clauses asserting each gate equation and the output; on every Boolean assignment to $x_1,\dots,x_n$ the new existential block is satisfiable exactly when $\psi$ holds, so truth is preserved. Next bound occurrences: for a variable $x$ with $p>0$ occurrences, replace the occurrences by new innermost existential copies $x^{(1)},\dots,x^{(p)}$ and add the clauses of the cycle $x\Rightarrow x^{(1)}\Rightarrow\cdots\Rightarrow x^{(p)}\Rightarrow x$, which force all copies to equal $x$. Afterwards every variable occurs in at most three clauses. Call the result $\Phi'=Q'_1z_1\cdots Q'_{n'}z_{n'}\bigwedge_{j=1}^m C_j$ with $n',m$ polynomial.

Over a field $K$ of characteristic two, map a literal to $z_i$ or $1+z_i$, a clause $C$ to $g_C=1+\prod_{\ell\in C}(1+\ell)$, and the matrix to $P=\prod_jg_{C_j}$. On $\{0,1\}^{n'}$ the polynomial $P$ equals the matrix, and its degree in each variable is at most three.

Following Shen~\cite{Shen}, write the value of $\Phi'$ as a sequence of unary operators applied to $P$:
\[
 h_0=O_1O_2\cdots O_T\,P,
\]
where each $O$ is one of
\begin{gather*}
 \forall_x h=h|_{x=0}\cdot h|_{x=1},\qquad \exists_x h=1+(1+h|_{x=0})(1+h|_{x=1}),\\
 L_x h=(1+x)\,h|_{x=0}+x\,h|_{x=1}.
\end{gather*}
The sequence is: multilinearize $P$ in every variable; then for $i=n'$ down to $1$, apply the quantifier of $z_i$ and multilinearize each variable $z_1,\dots,z_{i-1}$. Each $L_x$ preserves values on Boolean points and makes the degree in $x$ at most one without raising other degrees; a quantifier applied to a multilinear polynomial gives degree at most two in each remaining variable, since $\deg_v(h|_{x=0}h|_{x=1})\le\deg_vh|_{x=0}+\deg_vh|_{x=1}$. In order: the initial $L_{z_k}$ acts on $L_{z_{k-1}}\cdots L_{z_1}P$, of degree at most three in $z_k$; afterwards the polynomial is multilinear. If it is multilinear before the quantifier of $z_i$, that quantifier acts with degree at most one in $z_i$, the result has degree at most two in each of $z_1,\dots,z_{i-1}$, each following $L_{z_k}$ acts with degree at most two, and after them the polynomial is multilinear again. Restricting other coordinates to field elements does not raise a degree. Thus with $h_j=O_{j+1}\cdots O_TP$, every univariate restriction of $h_j$ along a coordinate line has degree at most $D=3$, $T=O(n'^2)$, and $h_0\in\{0,1\}$ equals the truth value of $\Phi$.

\subsection{One stage}
A \emph{claim} at stage $j$ consists of a point $z$ (an assignment of field values to the free variables of $h_j$) and two field elements $s,t$, and asserts $t=s\,h_j(z)$. The initial claim is $s=t=1$ about $h_0$; it is true iff $\Phi$ is true.

Let $O=O_{j+1}$ act on the variable $x$, let $H(X)$ be the restriction of $h_{j+1}$ to the line through $z$ in direction $x$ (for $\forall,\exists$ the variable $x$ is new; for $L_x$ it is the current coordinate, whose value at $z$ we denote $\nu$). So $\deg H\le D$, and $h_j(z)$ is $H(0)H(1)$, $1+(1+H(0))(1+H(1))$, or $(1+\nu)H(0)+\nu H(1)$.

\begin{lemma}\label{lem:stage}
In each case below the prover sends $u\in K$ and a polynomial $B$ of degree at most $D+1$, given by its coefficients; the verifier checks two or one affine endpoint equations, draws $r\in K$ uniformly, and moves to the claim $(z',s',t')$ about $h_{j+1}$ where $z'$ is $z$ with $x$ set to $r$, $s'=A(r)$ and $t'=B(r)$:
\begin{center}
\begin{tabular}{lll}\toprule
operator & $A(X)$ & endpoint checks\\\midrule
$\forall_x$ & $(1+X)s+Xu$ & $B(0)=u$,\quad $B(1)=t$\\
$\exists_x$ & $(1+X)s+Xu$ & $B(0)=s+u$,\quad $B(1)=u+s+t$\\
$L_x$ & $s$ (and $u$ unused) & $(1+\nu)B(0)+\nu B(1)=t$\\\bottomrule
\end{tabular}
\end{center}
If the claim is true, the choice $B=AH$ (with $u=sH(0)$ for $\forall$ and $u=s(1+H(0))$ for $\exists$) passes the checks and makes every new claim true. If the claim is false, then for every $(u,B)$ passing the checks, $\Pr_r[\text{new claim true}]\le(D+1)/|K|$.
\end{lemma}
\begin{proof}
The new claim is true iff $B(r)=A(r)H(r)$. Suppose $B=AH$ identically and the checks pass.
For $\forall$: $u=B(0)=A(0)H(0)=sH(0)$ and $t=B(1)=A(1)H(1)=uH(1)=sH(0)H(1)$, so the claim was true.
For $\exists$: $s+u=B(0)=sH(0)$ gives $u=s(1+H(0))$, and $u+s+t=B(1)=uH(1)$ gives $t=s+u(1+H(1))=s\bigl(1+(1+H(0))(1+H(1))\bigr)$, so the claim was true.
For $L_x$: $t=(1+\nu)sH(0)+\nu sH(1)=s\,h_j(z)$.
Hence on a false claim that passes the checks, $B-AH$ is a nonzero polynomial of degree at most $D+1$ and vanishes at a uniform $r$ with probability at most $(D+1)/|K|$. The completeness computations are the same identities read backwards (characteristic two, so signs do not matter). Zero values of $s$, $u$ or $H(i)$ need no separate treatment, since the argument only uses the polynomial identity.
\end{proof}

\subsection{The whole protocol, with explicit state}
The prover writes, at each stage, the words $u$, the $D+2$ coefficients of $B$, and after the challenge $r$ the new state $s',t'$. The verifier checks the endpoint equations and the transition equations $s'=(1+r)s+ru$ (or $s'=s$) and $t'=\sum_i B_ir^i$. At the end, with final point $z$ and state $(s,t)$, the prover writes $p_0,\dots,p_m$ and the verifier checks
\[
 p_0=s,\qquad p_\ell=g_{C_\ell}(z)\,p_{\ell-1}\ (1\le\ell\le m),\qquad p_m=t.
\]
These force $t=sP(z)=s\,h_T(z)$, so a false final claim is always rejected.

\begin{lemma}\label{lem:protocol}
Let $|K|\ge4T/\sigma$. The protocol has perfect completeness, and against every prover, including randomized provers whose coins are independent of future challenges, a false $\Phi$ is accepted with probability at most $\sigma$. Fix all public challenges. Then every check has the form $\rho(w)=0$ with
\[
 \rho(w)=L(w)+b,
\]
where $w$ is the vector of prover words, $L$ is $K$-linear and $L,b$ depend only on the public challenges. Each check reads a constant number of words at positions fixed by the schedule.
\end{lemma}
\begin{proof}
Completeness: the honest prover keeps every claim true by Lemma~\ref{lem:stage}, and the final chain passes. Soundness: if $\Phi$ is false the initial claim is false. A false final claim fails the chain. So acceptance requires that at some stage a false claim be followed by a true one; by Lemma~\ref{lem:stage}, conditional on the history before the challenge, this has probability at most $(D+1)/|K|=4/|K|$ at each stage, including for randomized provers whose message at that stage is independent of the challenge. A union bound over $T$ stages gives $4T/|K|\le\sigma$.
Affinity: in each endpoint check the unknowns are $u$, the coefficients of $B$ and the recorded $s,t$, entering linearly with coefficients that are constants or the public $\nu$; in the transition checks $s',t',s,u,B_i$ enter linearly with coefficients $1,r,r^i$; in the chain, $g_{C_\ell}(z)$ is a function of the public point. The coordinate $\nu$ and every coordinate of the final point $z$ is the most recent challenge assigned to that variable, a position fixed by the schedule, and each clause has three literals. So each check reads at most a constant number of words: at most five coefficients, two state words, $u$, one or two challenges, or three point coordinates and two chain words.
\end{proof}

Choose $K=\F_{2^k}$ with $2^k\ge4T/\sigma$, so $k=O(\log n)$. An irreducible polynomial of degree $k$ is found in polynomial time by enumerating monic polynomials of degree $k$ and testing irreducibility. A word is stored as $k$ bits.

\section{Encoding the protocol into two programs}\label{sec:encode}

Both tapes follow the protocol schedule: a prover word occupies $k$ \emph{mask} bits, a challenge occupies $k$ \emph{public} bits. Write $x$ for the mask words of the left tape and $y$ for those of the right tape, $r_L$ and $r_R$ for the two vectors of public words. The intended prover word is $w=x+y$. Let $\rho_1,\dots,\rho_{M_0}$ be the checks of Lemma~\ref{lem:protocol}, written $\rho_{j}^{r}(w)=L_j^r(w)+b_j^r$ when the public words are $r$. Define vector-valued programs
\[
 C_L=\bigl(r_L,\ (L^{r_L}_j(x)+b^{r_L}_j)_{j\le M_0}\bigr),\qquad C_R=\bigl(r_R,\ (L^{r_R}_j(y))_{j\le M_0}\bigr).
\]
The vector $r$ lists every challenge, including challenges whose coordinate is later overwritten.

\begin{lemma}\label{lem:vec}
$\max_e\Pr[C_L(X)=C_R(Y)]$ equals the maximum acceptance probability $v$ of the protocol.
\end{lemma}
\begin{proof}
First note that $C_L=C_R$ holds iff $r_L=r_R$ and $L_j^{r}(x)+b_j^r=L_j^r(y)$ for all $j$, where $r=r_L$; since $L^r_j$ is additive and the characteristic is two, the latter says $\rho_j^r(x+y)=0$. So equal colours mean: equal public words, and the words $x+y$ pass every check under these public words.

($\ge$) Take an optimal deterministic prover, which exists since the game is finite; its word at each prover slot is a function of the earlier challenges. Use $e_i=0$ at public bits, so $r_R=r_L$, and at the $k$ bits of a prover slot let $e_i$ be the corresponding bit of the prover's word computed from the earlier left challenges. Then $x+y$ is the prover's transcript, and the colours agree exactly when the prover is accepted.

($\le$) Given a coupling, define a randomized prover. It receives the verifier's challenges and writes them into the public bits of a simulated left tape; it fills the mask bits of the left tape with private fair coins. At each prover slot it computes the right bits of that slot by applying the coupling to the simulated prefixes, which is possible because no challenge arrives inside the slot, and it sends $x+y$. The simulated left tape is uniform, so the simulated pair has exactly the law of $(X,Y)$ under the coupling. The private coins are independent of future challenges. Whenever the colours agree, $r_R=r_L$ equals the real challenges and the sent words pass all checks, so the prover is accepted. Hence $\Pr[C_L=C_R]\le$ (acceptance probability of this randomized prover) $\le v$.
\end{proof}

\section{Decision trees: part (ii)}\label{sec:trees}

The colour has $M$ entries in $K$ (the challenges and the $M_0$ residuals). Let $J$ be the least power of two with $J\ge M$, pad both colours with $J-M$ zero entries, and append to the tape a selector $j$ of $\log_2J$ fresh bits, followed by a suffix with one bit for each pair $(j,c)\in[J]\times K$. Each program outputs the suffix bit at address $(j,\text{its own entry }j)$, where $j$ is its own selector.

By Lemma~\ref{lem:address}, $d=\frac12(1-p^*)$ with $p^*$ the best probability of equal addresses. Fix a coupling. The left selector $j_L$ is uniform and independent of everything before it, in particular of both colours. Equal addresses require $j_R=j_L$ and equal entries at position $j_L$. So
\[
 \Pr[\text{addresses equal}]\le\Pr[C_L[j_L]=C_R[j_L]]\le1-\frac{\Pr[C_L\neq C_R]}{J},
\]
because two unequal colours differ in at least one of the $J$ positions. If $\Phi$ is false, Lemma~\ref{lem:vec} and Lemma~\ref{lem:protocol} give $\Pr[C_L\ne C_R]\ge1-\sigma$ for every coupling, hence
\[
 d\ \ge\ \frac{1-\sigma}{2J}.
\]
If $\Phi$ is true, the honest coupling of Lemma~\ref{lem:vec} makes the colours equal with probability one; copying selector and suffix gives $d=0$. The outputs are suffix bits at addresses fixed before the suffix, so both programs are exactly balanced.

\emph{The trees.} A program first queries its $\log_2 J$ selector bits. Given $j$, the entry $C[j]$ is a challenge word or a residual, which reads a constant number of words (Lemma~\ref{lem:protocol}), that is $O(k)=O(\log n)$ tape bits; the tree queries them all, computes the entry, and queries one suffix bit. Its depth is $O(\log n)$, so it has polynomially many nodes and can be written out explicitly. The suffix has $J|K|$ bits, so $N\ge J|K|$; with $|K|(1-\sigma)\ge2$ we get $(1-\sigma)/(2J)\ge|K|(1-\sigma)/(2N)\ge1/N$. This proves part (ii).

\section{Sparse low-degree polynomials: part (i)}\label{sec:poly}

Here the Boolean output must have degree $O(\log^*N)$ as a multilinear polynomial over $\F_2$, so the selector-and-suffix step above, whose multiplexer has degree about $\log N$, cannot be used directly. The colours are first shrunk by repeated random fingerprints.

\subsection{Degree of the initial colours}
Identify $K$ with $\F_2^k$. Addition is coordinatewise, squaring is $\F_2$-linear, and multiplication is $\F_2$-bilinear. A challenge entry has degree $1$ in the tape bits. In a residual, a prover word times a public word has degree $2$; $\sum_iB_ir^i$ with $i\le D+1=4$ has degree at most $3$, since $r^3=r\cdot r^2$ and $r^2,r^4$ are linear in $r$; and $g_{C}(z)p$ multiplies at most three public literals and one prover word, degree at most $4$. Every bit of every entry is therefore a polynomial of degree at most $4$ in $O(\log n)$ tape bits, with polynomially many monomials, computable explicitly.

\subsection{Iterated fingerprints}
For a word $c\in\F_2^w$ fix $s=\lceil\sqrt{2w}\rceil+2$ and distinct squarefree monomials $\mu_1,\dots,\mu_w$ of degree at most two in $s$ variables (there are $1+s+\binom s2\ge w$). Put $P_c(z)=\sum_ic_i\mu_i(z)$ for $z\in\F_2^s$.

\begin{lemma}\label{lem:fp}
If $c\ne c'$ then $\Pr_z[P_c(z)\ne P_{c'}(z)]\ge1/4$.
\end{lemma}
\begin{proof}
$P_c-P_{c'}$ is a nonzero multilinear polynomial of degree $a\le2$. We show by induction on $a$ that a nonzero multilinear $Q$ of degree $a$ is nonzero on at least a $2^{-a}$ fraction of points. For $a=0$ it is the constant $1$. Otherwise pick a variable $x$ in a monomial of maximum degree and write $Q=xQ_1+Q_0$ with $Q_1\ne0$ of degree $a-1$. On the at least $2^{-(a-1)}$ fraction of settings of the other variables where $Q_1\ne0$, the two values of $x$ give different values of $Q$, so one of them is nonzero.
\end{proof}

\begin{lemma}[Iterated fingerprint]\label{lem:iter}
Fix $0<\tau<1$. Let the two programs compute $m$-bit colours whose bits are polynomials of degree at most $\delta$ with at most $S$ monomials each. One can construct exactly balanced Boolean functions on an extended tape such that: perfect causal agreement of the colours gives $d=0$; if every coupling makes the colours differ with probability at least $\alpha$, then $d\ge\alpha(1-\tau)/2$; the output degree is $O_\tau(\delta+\log^*(m+4))$; the added tape length, the number of output monomials and the construction time are polynomial in $m$, $S$ and the input size.
\end{lemma}
\begin{proof}
\emph{One pass.} Let the current colour have width $w\ge2$ and fix $0<\zeta<1$. Put
\[
 K_0=\lceil\log_2\log_2(w+16)\rceil+2,\qquad B=\lceil\log_{4/3}(K_0/\zeta)\rceil .
\]
Start with current word $c_0=$ the colour and an empty list of retained bits. At stage $\ell<K_0$, with $c_\ell$ of width $w_\ell$, read $B$ fresh seeds $z^{(1)},\dots,z^{(B)}\in\F_2^{s_\ell}$, $s_\ell=\lceil\sqrt{2w_\ell}\rceil+2$, append $P_{c_\ell}(z^{(1)}),\dots,P_{c_\ell}(z^{(B)})$ to the retained list, and let $c_{\ell+1}$ be the concatenation of the raw seeds. Each program does this on its own tape. The pass outputs (retained list, $c_{K_0}$).

\emph{Loss.} Fix a coupling and consider the joint data (left list, left word) and (right list, right word) after each stage. If the lists differ, they keep differing. Suppose they agree but $c_\ell^L\ne c_\ell^R$. For the data to be equal after the stage we need $z^{(b),R}=z^{(b),L}$ for all $b$ and $P_{c^L_\ell}(z^{(b),L})=P_{c^R_\ell}(z^{(b),R})$ for all $b$, which implies $P_{c^L_\ell}(z^{(b),L})=P_{c^R_\ell}(z^{(b),L})$ for all $b$. Conditional on the joint past, the left seeds are fresh and independent, so by Lemma~\ref{lem:fp} this has probability at most $(3/4)^B\le\zeta/K_0$. By a union bound over stages, conditional on the colours entering the pass being unequal, the outputs are equal with probability at most $\zeta$. Equal colours and identical seeds give equal outputs.

\emph{Width and degree.} $w_{\ell+1}=Bs_\ell\le6B\sqrt{w_\ell}$, hence $w_{K_0}\le(6B)^{2}w^{2^{-K_0}}\le2(6B)^2$ because $2^{K_0}\ge4\log_2(w+16)$. The output width is at most $BK_0+72B^2$. If the colour bits have degree at most $e$, the first $B$ evaluations have degree at most $e+2$; later evaluations multiply one raw seed bit by at most two fresh seed bits, degree at most $3$; raw seeds have degree $1$. So the output degree is at most $\max(e+2,3)$.

\emph{Successive passes.} Choose a large constant $U_0=U_0(\tau)$ and let $U_{j+1}=2^{U_j}$. While the width $w$ exceeds $U_0$, take the least $j$ with $w\le U_j$ (decided by comparing $U_{j-1}$ with $\lceil\log_2w\rceil$, so the towers are never written down) and run one pass with $\zeta_j=\tau/(2(j+1)^2)$. Then $j\le1+\log_2w$, so $K_0,B=O_\tau(\log\log w)$ and the new width is $O_\tau((\log\log w)^2)$. Choosing $U_0$ large makes this at most $U_{j-1}$, so the index $j$ strictly decreases from pass to pass. Each index is used at most once, there are $O(\log^*(m+4))$ passes, and the total conditional loss is at most $\sum_{j\ge0}\zeta_j=\tau\pi^2/12<\tau$. Hence if the initial colours differ with probability at least $\alpha$, the final colours differ with probability at least $\alpha(1-\tau)$. Each pass raises the degree by at most two.

\emph{Final multiplexer.} When the width is at most $U_0$, append a suffix with one bit $Z_a$ per $a\in\F_2^{\le U_0}$ and output $\sum_aZ_a\prod_i(1+c_i+a_i)$, the suffix bit at the final colour. By Lemma~\ref{lem:address}, $d\ge\frac12\alpha(1-\tau)$, the output is exactly balanced, and perfect agreement gives $d=0$. The degree is at most $1+U_0\cdot(\delta+O(\log^*(m+4)))$, which is $O_\tau(\delta+\log^*(m+4))$.

\emph{Size.} If a pass input has at most $T_0$ monomials per bit, the first-stage evaluations have at most $wT_0$; later ones involve only raw bits and have at most $w$ monomials. Taking $U_0$ large ensures $6B\le\sqrt w$ for every executed pass, so intermediate widths stay at most $w$. Widths of successive passes fall at least by square roots, so the product of pass widths is at most $m^2$ and sparsities stay polynomial; the multiplexer has a constant number of factors. Each pass adds at most $K_0w$ seed bits.
\end{proof}

\subsection{Proof of part (i)}
Apply Lemma~\ref{lem:iter} to the colours of Section~\ref{sec:encode} with $\delta=4$ and $m=O(Mk)$. Choose the protocol soundness $\sigma$ and $\tau$ with $(1-\sigma)(1-\tau)/2\ge\gamma$, possible since $\gamma<1/2$. A true $\Phi$ gives $d=0$; a false $\Phi$ gives colour disagreement at least $1-\sigma$ under every coupling, hence $d\ge\gamma$. The output degree is $O_\gamma(\log^*(N+4))$ since $m\le N$. A polynomial over $\F_2$ with polynomially many monomials is a depth-two $\mathsf{AC}^0[2]$ circuit. Together with membership this proves Theorem~\ref{thm:main}.\qed

\section{The value compiler}\label{sec:vcstatement}

An \emph{online game} has positions $1,\dots,n$, each a Nature position or a prover position. Nature positions hold fair bits; at a prover position the prover chooses a bit as a function of the earlier bits. After position $n$ a \emph{test selector} $\sigma$ of $O(\log n)$ fair bits is drawn. Each $\sigma$ specifies $k$ parities $q_{\sigma,1},\dots,q_{\sigma,k}$ of the transcript $u\in\{0,1\}^n$ and a predicate $D_\sigma:\{0,1\}^k\to\{0,1\}$, both computable in polynomial time from $\sigma$. The test passes if $D_\sigma(q_\sigma(u))=1$. Let $w$ be the largest passing probability over prover strategies; randomized provers do no better.

A public-coin protocol with a fixed message schedule and a polynomial-size decision circuit $V$ on the transcript is an online game once a terminal test is chosen; the two choices below give the two versions of the compiler.

\begin{theorem}[Value compiler]\label{thm:vc}
There is an absolute dyadic constant $b>0$ and a polynomial-time construction that maps a fixed-schedule public-coin protocol with polynomial-size decision circuit and value $v$ to two exactly balanced Boolean functions with
\[
 d(F,G)=\tfrac14-b\,v .
\]
The tape is the transcript, then a logarithmic-length selector, then a fresh suffix; each output is the suffix bit whose address is the selector together with one parity of the program's own transcript bits. An elementary version without proofs of proximity gives $d=\frac3{16}+\frac{1-v}{8M}$, with $M$ a power of two of the order of the size of $V$.
\end{theorem}

\section{The sign game}

\begin{lemma}\label{lem:sign}
For an online game with value $w$ and tests of arity $k$, let $L=2^{\lceil k/2\rceil}$. There are exactly balanced $F,G$, constructible in polynomial time, with
\[
 d(F,G)=\frac14-\frac{2w-1}{4L}.
\]
\end{lemma}

\paragraph{Shares.} The tape repeats the game positions. At a Nature position $i$ the left program's share is $a^L_i=X_i$ and the right program's share is $a^R_i=0$ (the right program ignores that bit). At a prover position the shares are $a^L_i=X_i$ and $a^R_i=Y_i$. The \emph{decoded} transcript is $u=a^L\oplus a^R$: at a Nature position it is the left bit, at a prover position it is the flip $X_i\oplus Y_i=e_i$. Since the $q_{\sigma,i}$ are parities, $q_{\sigma,i}(u)=q_{\sigma,i}(a^L)\oplus q_{\sigma,i}(a^R)$.

\begin{lemma}\label{lem:shares}
(a) For every prover strategy there is a coupling under which the decoded transcript has the law of the game transcript. (b) Under every coupling, the decoded transcript has the law of the transcript of some randomized prover whose coins are independent of future Nature bits.
\end{lemma}
\begin{proof}
(a) Copy at Nature positions ($e_i=0$) and set $e_i$ to the prover's bit, a function of the earlier decoded bits, which are functions of the past. (b) The randomized prover keeps the left bits at prover positions as private fair coins and simulates the right tape by the coupling; Nature's bits are the left bits at Nature positions, which are fresh. At a prover position it outputs $e_i$, a function of the simulated past.
\end{proof}

\paragraph{Fourier signs.} Write $h_\sigma=2D_\sigma-1$ and expand $h_\sigma(q)=\sum_{S\subseteq[k]}\widehat h_\sigma(S)\chi_S(q)$, $\chi_S(q)=(-1)^{\sum_{i\in S}q_i}$. By Parseval $\sum_S\widehat h_\sigma(S)^2=1$, so by Cauchy--Schwarz $\sum_S|\widehat h_\sigma(S)|\le2^{k/2}\le L$. Each $\widehat h_\sigma(S)$ is a multiple of $2^{-k}$. Extend the selector by $k+\log_2L+1$ further fair bits. With probability $|\widehat h_\sigma(S)|/L$ (a multiple of $2^{-k-\log_2L}$, realized by a block of values of the first $k+\log_2L$ extra bits) the extended selector picks $S$; in the remaining mass, at least $0$, it falls back. Signs:
\[
 s_L=\sgn\widehat h_\sigma(S)\cdot\chi_S\bigl(q_\sigma(a^L)\bigr),\qquad s_R=\chi_S\bigl(q_\sigma(a^R)\bigr),
\]
and on fallback $s_L=1$, $s_R=(-1)^c$ with $c$ the last extra bit. With a common extended selector $\bar\sigma$ and fixed shares,
\[
 \E_{\bar\sigma}[s_Ls_R\mid\sigma]=\sum_S\frac{|\widehat h_\sigma(S)|}{L}\sgn\widehat h_\sigma(S)\chi_S(q_\sigma(u))+0=\frac{h_\sigma(q_\sigma(u))}{L}.
\]

\paragraph{Colours.} The left colour is $(\bar\sigma_L,s_L)$, computed from the left shares and left extended selector, and the right colour is $(\bar\sigma_R,s_R)$ likewise. Let $p^*$ be the largest agreement probability over couplings.

\begin{lemma}\label{lem:colour}
$p^*=\frac12+\frac{2w-1}{2L}$.
\end{lemma}
\begin{proof}
($\ge$) Use the coupling of Lemma~\ref{lem:shares}(a) for an optimal prover and the identity on the selector. Then $\bar\sigma_L=\bar\sigma_R$ and
\[
 \Pr[s_L=s_R]=\E\Bigl[\tfrac{1+s_Ls_R}2\Bigr]=\tfrac12+\tfrac1{2L}\E\bigl[h_\sigma(q_\sigma(u))\bigr]=\tfrac12+\tfrac{2w-1}{2L}.
\]
($\le$) Fix a coupling. Write $s_R(\bar\sigma)$ for the right sign computed from the right shares with selector $\bar\sigma$. Agreement implies $\bar\sigma_R=\bar\sigma_L$ and $s_L(\bar\sigma_L)=s_R(\bar\sigma_L)$, so
\[
 \Pr[\text{colours agree}]\le\Pr[s_L(\bar\sigma_L)=s_R(\bar\sigma_L)].
\]
The shares are functions of the tapes up to position $n$, and $\bar\sigma_L$ consists of later left bits, so it is uniform and independent of both share vectors. Hence the right side equals $\frac12+\frac1{2L}\E[h_\sigma(q_\sigma(u))]$ with $u$ the decoded transcript. By Lemma~\ref{lem:shares}(b), $\E[h_\sigma(q_\sigma(u))]=2\Pr[\text{pass}]-1\le2w-1$.
\end{proof}

\begin{proof}[Proof of Lemma~\ref{lem:sign}]
Give each colour its own suffix bit and apply Lemma~\ref{lem:address}: $d=\frac12(1-p^*)=\frac14-\frac{2w-1}{4L}$. The number of colours is twice the number of extended selectors, which is polynomial.
\end{proof}

\section{Two terminal tests}\label{sec:terminal}

\paragraph{Elementary version.} Let $V$ have $g$ fan-in-two gates. Append $g$ prover positions holding claimed gate values. The tests are: each gate equation (reading the gate value and its two inputs, transcript or gate bits), and ``the output gate equals $1$''. Pad with always-passing tests to $M=2^{\lceil\log_2(g+1)\rceil}$ and let $\sigma$ be uniform on $[M]$. For a fixed transcript $z$: if $V(z)=1$ the true gate values pass every test; if $V(z)=0$ the true values fail only the output test, and any other values fail some gate equation, since satisfying all gate equations forces the true evaluation. The gate values are chosen after $z$, so the prover's best is $1$ or $1-1/M$ according to $V(z)$, and
\[
 w=1-\frac{1-v}{M}.
\]
Here $k=3$ and $L=4$, so Lemma~\ref{lem:sign} gives $d=\frac14-\frac{1-2(1-v)/M}{16}=\frac3{16}+\frac{1-v}{8M}$. With the selector read first, each parity reads at most three positions, so the programs are explicit decision trees of logarithmic depth.

\paragraph{Constant slope.} Fix an explicit injective linear code $E:\F_2^n\to\F_2^{N'}$ with relative distance at least $1/4$, for example a Reed--Solomon code over $\F_{2^a}$, $2n\le2^a<4n$, with field elements written in the binary Hadamard code; a generator matrix and a linear left inverse are computable in polynomial time. Let $C(w')$ apply the left inverse, re-encode to check $w'\in E(\F_2^n)$, and apply $V$; its accepting inputs are exactly $\{E(z):V(z)=1\}$.

Use the PCP of proximity for circuit value of Ben-Sasson, Goldreich, Harsha, Sudan and Vadhan~\cite[Definition~2.3, Theorem~3.3 and Corollary~3.4]{BGHSV} at a fixed proximity parameter $1/t<1/4$: perfect completeness, soundness error at most $1/2$ for inputs $1/t$-far from the accepting set, $O(1)$ nonadaptive queries and $O(\log|C|)$ random bits. After $z$, the prover writes a switch bit and a proof. The selector is the tester's seed together with one extra fair bit $\beta$. With switch $0$ the test outputs $\beta$; with switch $1$ it runs the tester on the implicit input $E(z)$ and the proof. If $V(z)=0$ then $E(z)$ has distance at least $1/4$ from every accepting input (it is a codeword outside the accepting set, or the set is empty), so every proof passes with probability at most $1/2$, and switch $0$ achieves exactly $1/2$. If $V(z)=1$ an honest proof passes with probability $1$. The proof is chosen after $z$, so
\[
 w=\frac{1+v}2 .
\]
Every queried bit (code coordinate, proof bit, switch) is a parity of transcript and proof positions, since $E$ is linear; together with $\beta$ the arity is an absolute constant $k$. Lemma~\ref{lem:sign} gives $d=\frac14-\frac{v}{4L}$, so $b=1/(4L)$. This proves Theorem~\ref{thm:vc}.\qed

\section{Corollaries}

\begin{corollary}[Passes]\label{cor:passes}
Exact causal distance is computable in polynomial time for explicit one-pass programs. There are constants $0<\alpha<\beta<1/4$ such that distinguishing $d\le\alpha$ from $d\ge\beta$ is $\PS$-complete for explicit polynomial-width two-pass programs with balanced outputs.
\end{corollary}
\begin{proof}
The one-pass algorithm is Lemma~\ref{lem:basic}(c) on pairs of states, valid because a residual function depends only on its state. For hardness take Shamir's protocol~\cite{Shamir} with fixed schedule, completeness $\ge2/3$ and soundness $\le1/3$, and set $\alpha=\frac14-\frac{2b}3$, $\beta=\frac14-\frac b3$. On the first scan a program stores the selector, on the second it accumulates the selected parity and reads the addressed suffix bit; it keeps $O(\log N)$ bits of state. Membership is depth-first evaluation of the recursion with stored prefixes.
\end{proof}

\begin{corollary}[Reading the selector early]\label{cor:early}
Let the chronological order be (transcript $P$, selector $S$, suffix $U$) and let both programs read once in the order $(S,P,U)$. The fixed-gap problem stays $\PS$-complete with $|S|=O(\log N)$, and is in polynomial time for $|S|=O(1)$.
\end{corollary}
\begin{proof}
Hardness: after reading $S$ a single parity accumulator suffices. Upper bound: a time-order simulator keeps one state for each of the $2^{|S|}$ selector values during $P$, has width at most $2^{|S|}W^{2^{|S|}}$, and the one-pass algorithm applies.
\end{proof}

\begin{corollary}[Forgetting a bit]\label{cor:forget}
Let $J_i(F)$ be the least causal distance from $F$ to a function not depending on bit $i$. Then $J_i(F)=\frac12\E_ud(F_{u0},F_{u1})$ over uniform prefixes $u$ of length $i-1$; it is computable exactly for one-pass programs, and the thresholds $\alpha/2,\beta/2$ are $\PS$-complete to separate for two-pass programs.
\end{corollary}
\begin{proof}
At a coupled prefix pair, the approximating side has one residual $C$ for both values of bit $i$, so the conditional loss is at least $\frac12(d(F_{u0},C)+d(F_{u1},C))\ge\frac12d(F_{u0},F_{u1})$, with equality for $C=F_{u0}$. For hardness let the first bit select between the two members of the hard pair.
\end{proof}

\begin{theorem}[Reversing the read order]\label{thm:reverse}
A \emph{reverse} OBDD reads every bit once, in the order $N,N-1,\dots,1$. Fix $0<\gamma<\frac12$.
\begin{enumerate}[nosep,label=(\alph*)]
\item Distinguishing $d=0$ from $d\ge\gamma$ is $\PS$-complete for pairs of exactly balanced reverse OBDDs of polynomial width, given explicitly. For OBDDs that read in time order the exact distance is computable in polynomial time (Corollary~\ref{cor:passes}).
\item On pairs of exactly balanced reverse OBDDs of polynomial width with $d=0$, it is $\PS$-complete to decide whether an optimal coupling copies the first bit ($e_1=0$) or flips it ($e_1=1$). The other first action forces disagreement at least $\gamma$.
\end{enumerate}
\end{theorem}
\begin{proof}
\emph{Membership.} The recursion of Lemma~\ref{lem:basic}(c), evaluated depth first, runs in polynomial space; for (b) evaluate it with the first action fixed.

\emph{Blocks.} Let $\Phi$ be a quantified Boolean formula and take the protocol of Lemma~\ref{lem:protocol} with $\sigma=\frac14$, encoded as in Section~\ref{sec:encode}. Pad the colours $C_L,C_R$ with zero entries to $J$ entries, $J$ a power of two. A \emph{block} is one copy of the protocol tape followed by a selector of $\log_2J$ fresh bits, and the block colour of a program is $(j,C[j])$ for its own selector $j$ and colour $C$. If $\Phi$ is true, copying the public bits and the selector and flipping by the honest prover's words makes the two block colours equal. Suppose that $\Phi$ is false, and fix the joint history before a block. A coupling is then a coupling of the fresh block, so by Lemma~\ref{lem:vec} the full colours agree with probability at most $\sigma$. The left selector is uniform given both full colours, and equal block colours need $j_R=j_L$ and equal entries at $j_L$; two unequal colours differ in at least one of $J$ entries. So the block colours agree with conditional probability at most $1-(1-\sigma)/J$. Concatenate $L=\lceil J\ln(1/\eta)/(1-\sigma)\rceil$ blocks; the concatenated colours, of polynomial length $w$, agree with probability at most $\eta$.

\emph{Hashing.} At a stage with colours of $v$ bits $c_0,\dots,c_{v-1}$, append a fresh seed $s\in\F_{2^\beta}$ with $\beta=\lceil3\log_2(v+1)\rceil$ and replace the colour $c$ by $(s,\sum_ic_is^i)$, of $2\beta$ bits. If the two old colours differ, the new ones agree only if the seeds agree and the left seed is a root of a fixed nonzero polynomial of degree less than $v$; given the history, the left seed is uniform, so this has probability at most $(v-1)/2^\beta\le v^{-2}$. Equal colours stay equal by copying the seeds. Fix a constant $W$ with $2\lceil3\log_2(v+1)\rceil\le v/2$ for all $v>W$, and repeat stages while $v>W$. The lengths decrease strictly, so all stages together repair an unequal colour with probability at most $\sum_{v>W}v^{-2}\le1/W$. Finally append $2^W$ suffix bits and let each program output the suffix bit addressed by its final colour. By Lemma~\ref{lem:address} the programs are exactly balanced, $d=0$ if $\Phi$ is true, and $d\ge\frac12(1-\eta-\frac1W)\ge\gamma$ if $\Phi$ is false, for $\eta=1/W$ and $W$ large in terms of $\gamma$.

\emph{Reverse evaluation.} Order the colour bits so that later blocks have higher indices. Reading backwards, a program first reads and stores the suffix and the seeds; the seeds take $O(\log w)$ bits in all, since the lengths shrink geometrically after the first stage. It then reads the blocks from the last to the first. In each block it reads the selector $j$ first, and then keeps only the $O(1)$ words that entry $C[j]$ reads, at positions fixed by $j$ and the schedule (Lemma~\ref{lem:protocol}), which takes $O(\log n)$ bits. On reaching the first bit of the block it knows the block colour, and it feeds its bits, in decreasing index order, into a Horner accumulator for $\sum_ic_is_1^i$, with $s_1$ the stored first seed. After the first block it computes the later stages from the accumulator and the stored seeds and outputs the addressed suffix bit. Its state has $O(\log n)$ bits, so it is an OBDD of polynomial width, and the states and transitions are listed in polynomial time; the fields $\F_{2^\beta}$ have $\beta=O(\log n)$, so irreducible polynomials are found by enumeration. This proves (a).

\emph{The first action.} For (b), change the initial claim of the protocol from $s=t=1$ to $s=1$, $t=a$, a declared bit. Its truth value is $[a=h_0]$, where $h_0$ is the truth value of $\Phi$, and the proof of Lemma~\ref{lem:protocol} applies unchanged: if $a=h_0$ the honest prover passes with probability one, and otherwise every prover passes with probability at most $\sigma$. Put one new bit at time $1$ on each tape, let $a=X_1\oplus Y_1$, and use this initial claim in every block. The checks that read $t$ are affine in $a$, so they split between the two programs with $X_1$ on the left and $Y_1$ on the right. The action $e_1=0$ declares $a=0$ and $e_1=1$ declares $a=1$. The action with $a=h_0$ leaves the honest coupling, so $d=0$. After the other action every block faces a false initial claim, and the bounds above hold given the history, so the disagreement is at least $\gamma$. Deciding which action is optimal decides $\Phi$. A reverse program reads $X_1$ last; it runs the evaluation for both values of this bit in parallel and selects one at the end, which doubles the width.
\end{proof}

So a polynomial-time procedure that returns, on these promised instances, a causal coupling of disagreement below $\gamma$ whose first action can be read off in polynomial time would give $\Ptime=\PS$; a randomized coupling of disagreement $\delta$ takes the wrong first action with probability at most $\delta/\gamma$. In the language of Lemma~\ref{lem:basic}(a), part (a) is promise hardness of near-isomorphism for complete binary trees whose leaf labels are given by reverse OBDDs: an isomorphism exists, or every automorphism mismatches a $\gamma$ fraction of the leaves. Reading in time order is what makes the recursion of Lemma~\ref{lem:basic}(c) depend only on the pair of current states; read backwards, the programs can apply the hash seeds before the colour, which a time-order program of polynomial width cannot do.

\begin{proposition}[Reverse OBDDs of logarithmic width]\label{prop:rev-obdd-log}
For explicit reverse OBDDs of widths $W_F$ and $W_G$, each program has an explicit time-order OBDD of width at most $2^{W_F}$, respectively $2^{W_G}$, and $d(F,G)$ is computable exactly with $O(N2^{W_F+W_G})$ arithmetic operations on $O(N)$-bit integers, after $O(N(W_F2^{W_F}+W_G2^{W_G}))$ bit operations to build the two time-order programs. In particular the exact distance is computable in polynomial time when $W_F,W_G=O(\log N)$, and in quasi-polynomial time when they are polylogarithmic.
\end{proposition}
\begin{proof}
Let $V_i$ be the set of nodes of $F$ that are about to read $x_i$, so that $V_N$ is the root, $V_0=\{0,1\}$ are the sinks, and $\delta_{i+1}:V_{i+1}\times\{0,1\}\to V_i$ are the transitions. For a prefix $u=(x_1,\dots,x_i)$ let $g_u:V_i\to\{0,1\}$ give the output reached from each node of $V_i$ by reading $x_i,\dots,x_1$. Then $g_\emptyset$ is the identity of $V_0$, $g_{ub}(w)=g_u(\delta_{i+1}(w,b))$ for $w\in V_{i+1}$, and $g_u(\mathrm{root})=F(u)$ for $|u|=N$. The residual $F_u$ is determined by $g_u$: it is the output of the top part of the diagram, which reads $x_N,\dots,x_{i+1}$ down to $V_i$, composed with $g_u$. So the reachable vectors $g_u$, at most $2^{|V_i|}$ at time $i$, are the states of a time-order OBDD for $F$, built layer by layer with the update rule. The one-pass algorithm of Corollary~\ref{cor:passes} on the two time-order programs gives $d(F,G)$.
\end{proof}

So for reverse OBDDs the exact distance is polynomial at logarithmic width, while at polynomial width the fixed-gap problem is $\PS$-complete (Theorem~\ref{thm:reverse}). Which widths in between are hard is open.

\section{Two versus three queried prover bits}\label{sec:width}

The checks of Lemma~\ref{lem:protocol} read a constant number of prover words. How few prover bits can a single check read before the online game becomes easy? The answer is between two and three.

Consider a polynomial-round public-coin protocol with an oblivious schedule for receiving prover bits and revealing independent public bits. The final public tape specifies in polynomial time one signed parity equation on at most $k$ prover bits. Its indices and sign depend only on the public tape. Write $v$ for its optimal acceptance probability. We compare $v=1$ with $v\le1-\eps$ for a specified inverse-polynomial gap. This protocol formulation allows an arbitrary polynomial-time dependence on public coins.

\begin{theorem}\label{thm:width}
The promise problem at $k=2$ belongs to promise-$\mathsf{coNP}$. At $k=3$ it is $\PS$-complete for an inverse-polynomial gap.
\end{theorem}
\begin{proof}
For $k=2$, make a vertex for each prover position together with the public prefix preceding it. An assignment of vertex bits is exactly a deterministic prover strategy: its earlier replies are already determined by those public bits. A public tape selects an undirected signed edge imposing $x_u+x_v=b$ over $\FP_2$. Use a reference vertex for unary equations and loops for constant equations. A global flip fixes the reference without changing edge parities. Weight edges by their sampling probabilities. Then $1-v$ is the minimum weight violated by a labeling. There are $K_0\le1+p2^R$ vertices for $p$ prover positions and $R$ public bits.

We show that weight at least $\eps$ forces a signed-inconsistent closed walk of length $O(\log(2K_0)/\eps)$. Use the usual unweighted shortest-path metric on the support. Put $L=\lceil4\log(2K_0)/\eps\rceil$, using natural log. Choose a random vertex permutation and an independent integer $r$ uniform from $L$ through $2L-1$. Assign each vertex to the earliest center within distance $r$. For adjacent $u,v$, separation requires the earliest vertex in the union of the two balls to lie outside the intersection. With $B_j=B(u,j)$ its probability at fixed $r$ is bounded by
\[
 1-|B_{r-1}|/|B_{r+1}|\ \le\ \log |B_{r+1}|-\log |B_{r-1}|.
\]
Summing over radii telescopes and gives separation probability at most $2\log K_0/L$. Some partition thus cuts less than $\eps$ edge weight. Inside each cluster label vertices by propagating edge signs along chosen shortest paths from its center (these paths may leave the cluster). A violated internal edge gives an inconsistent closed walk through the center of length at most $4L+1$. If no such walk exists, the labeling violates weight less than $\eps$, a contradiction. The geometric argument is related to short odd-cycle witnesses in bipartiteness testing~\cite{GR,Goldreich}. A certificate for the no case now lists a public tape generating each edge of the walk. Endpoint names and the odd sum of signs can be checked in deterministic polynomial time.

For $k=3$, use the protocol of Lemma~\ref{lem:protocol} with a fixed constant soundness $\sigma$, its words written in binary. Conditioned on its public tape, its binary residual bits are polynomially many explicit affine forms. After all original messages and challenges, let the prover supply every partial parity for evaluating these forms on its own earlier bits. Check initialization, successive partial sums and a final zero for each form. Each check uses at most three prover bits. Zero coefficients give copy equations. A fresh uniform public selector chooses one check from a fixed, polynomially padded power-of-two list, with each genuine check present. If the original residual vector was nonzero, at least one check fails for every extension. A true QBF passes all checks on all tapes, and a false one fails the sampled check with probability at least $(1-\sigma)$ divided by the padded length. Polynomial-space membership follows by backward induction on messages and coins.
\end{proof}

\begin{remark}[Other two-bit tests]\label{rem:twobit}
The upper bound for $k=2$ holds when the final public tape specifies an arbitrary predicate of two prover bits, and also when the position of the second bit depends on the value of the first. Use the vertices of the proof as Boolean variables. For a fixed public tape the test is a decision tree of depth at most two, and each rejecting leaf forbids one conjunction of at most two literals; its negation is a clause of width at most two, and there are at most four per tape. A prover strategy is an assignment, and the weight of the clauses it violates is its rejection probability. Suppose that every assignment violates weight at least $\eps$. Let $G$ be the implication graph of all clauses, on $2K_0$ literals. The directed low-diameter decomposition of~\cite{BFHL} gives, for every $D\ge1$, a random set of arcs whose removal leaves strongly connected components of diameter at most $D$ measured in $G$, each arc being removed with probability at most $c\log(2K_0)\log\log(4K_0)/D$ for an absolute constant $c$. Discard every public tape one of whose at most eight implications is removed; for $D>8c\log(2K_0)\log\log(4K_0)/\eps$ some outcome discards weight less than $\eps$. The clauses of the remaining tapes are then unsatisfiable, so by the 2-SAT criterion some literal and its negation lie in one strongly connected component of the remaining graph, and $G$ contains paths between them in both directions of length at most $D$. These two paths are a certificate of polynomial length: it lists, for each implication, a public tape and rejecting leaf generating it, and a strategy accepted with probability one satisfies every clause, so no such certificate exists. The certificate has length $O(\eps^{-1}\log K_0\log\log K_0)$, in place of $O(\eps^{-1}\log K_0)$ for parity checks.
\end{remark}

\section{Stochastic satisfiability and an exact identity}\label{sec:ssat}

The value compiler loses a constant factor in the slope. For stochastic satisfiability there is a direct reduction with an exact formula and a transparent role for the order of moves.

A stochastic 3-CNF fixes a sequence of variables, each set either by Nature with a fresh fair bit or by a player who sees the earlier choices. Let $v$ be the largest expected fraction of satisfied clauses over online strategies of the player.

\begin{theorem}\label{thm:ssat}
From a stochastic 3-CNF with $M$ clauses, $M$ a power of two, one can construct in polynomial time two exactly balanced Boolean functions, given by explicit decision trees of depth at most $\log_2M+7$ with $O(M)$ leaves, such that
\[
 d(F,G)=\tfrac12-\tfrac14\,v .
\]
Consequently there is an absolute $\delta>0$ such that distinguishing $d\le\frac14$ from $d\ge\frac14+\delta$ is $\PS$-complete for exactly balanced explicit decision trees of logarithmic depth. The trees may query the tape in any order; the coupling must respect the time order.
\end{theorem}

\begin{example}
Take the clauses $(u\lor r)$ and $(\neg u\lor\neg r)$, where $r$ is a Nature bit. If the player sets $u$ before $r$ arrives, the best fraction is $3/4$ and $d=5/16$. If $r$ arrives first, $u=1-r$ satisfies both clauses and $d=1/4$. The output distributions are the same in both cases.
\end{example}

\begin{proof}
\emph{Padding.} Pad to a power of two with tautologies, repeating literals so that every clause has three. Padding preserves value $1$ and shrinks a promised gap below $1$ by at most a factor of two. Condon, Feigenbaum, Lund and Shor give $\PS$-hard instances with value $1$ against value at most $1-\gamma$ for an absolute $\gamma>0$~\cite[Theorem~3.1 and its proof]{CFLS}.

\emph{Encoding a play.} Use one tape bit per variable. At a Nature position the decoded value is $z_i=X_i$; at a player position it is the flip $z_i=X_i\oplus Y_i=e_i$. These are additive shares known locally: the left share is $X_i$ at every position, the right share is $0$ at Nature positions and $Y_i$ at player positions. For a negated literal add $1$ to its left share. Any online player strategy is implemented by the flips. Conversely a coupling yields a randomized online player, whose extra randomness consists of earlier left bits at player positions; these can be generated privately and are independent of future Nature bits.

\emph{Testing one clause.} After the play each tape reads a clause address $J$ and three bits giving a subset $S\subseteq\{1,2,3\}$. The left tape computes $L$, the parity of the left shares of the literals of clause $J_X$ selected by $S_X$; the right tape computes $R$ from its own address, subset and right shares. The colours are
\[
 C_X=(J_X,S_X,L),\qquad C_Y=(J_Y,S_Y,1\oplus R).
\]
When addresses and subsets match, the colours agree exactly when the selected literal values have odd parity. A false clause never passes. For a true clause exactly half of the eight subsets pass, since its vector of literal values is nonzero. If the tags differ the colours differ. For any play and any continuation, agreement implies passing the test named by the fresh uniform left tag, and copying the tags attains this. So the best probability of equal colours is exactly $v/2$.

\emph{One fair bit.} Give each of the $16M$ colours its own position in a fresh suffix and output the addressed bit. By Lemma~\ref{lem:address}, $d=\frac12(1-\frac v2)$.

\emph{Size and membership.} A tree reads the tag, then at most three earlier bits, then one suffix bit. It has $O(M)$ leaves and depth at most $\log_2M+7$. Membership in $\PS$ is Lemma~\ref{lem:basic}(c).
\end{proof}

\paragraph{The size of a good coupling.} If every low-distance instance of Theorem~\ref{thm:ssat} had a coupling with disagreement at most $\frac14+\frac\delta3$ computed by a polynomial-size circuit (a circuit that takes a time and a prefix pair and returns the flip), then $\PS=\MA$. Merlin sends the circuit; Arthur runs the coupling on independent tapes and estimates its disagreement to within $\delta/4$. The overview proves the matching completeness statement: deciding whether some coupling of a given size reaches a given disagreement is $\MA$-complete at inverse-polynomial gaps and $\NP^{\PP}$-complete with arbitrary rational thresholds~\cite[Theorem~4.3]{OV}.

\section{Distance near one half}\label{sec:half}

For balanced programs $d\le\frac12$, since independent tapes give disagreement $\frac12$. How close to $\frac12$ can the no-instances be pushed while keeping $\PS$-hardness? Repeating the address construction answers this up to a constant factor.

For a Boolean function $P$ on $m$ bits and an integer $\ell\ge1$ let $A_\ell(P)$ be the following function on $\ell m+2^\ell$ bits. Apply $P$ to each of $\ell$ consecutive blocks of $m$ bits, read the $\ell$ values as an address in $\{0,\dots,2^\ell-1\}$, and return the bit at this address in the last $2^\ell$ bits. By Lemma~\ref{lem:address}, $A_\ell(P)$ is exactly balanced for every $P$.

\begin{lemma}[Amplification]\label{lem:amplify}
For all Boolean functions $P,Q$ on $m$ bits and all $\ell\ge1$,
\[
 d\bigl(A_\ell(P),A_\ell(Q)\bigr)=d\bigl(A_\ell(P),1-A_\ell(Q)\bigr)=\frac{1-(1-d(P,Q))^\ell}2 .
\]
\end{lemma}
\begin{proof}
By Lemma~\ref{lem:address}, $d(A_\ell(P),A_\ell(Q))=\frac12(1-p^*)$, where $p^*$ is the largest probability, over causal couplings of the first $\ell m$ bits, that the two addresses are equal. Fix such a coupling and a block. Given the joint history before the block, the two tapes continue as a causal coupling of uniform tapes, so the two values of $P$ and $Q$ on the block agree with conditional probability at most $1-d(P,Q)$. The event that the earlier values agreed is determined by that history, so $p^*\le(1-d(P,Q))^\ell$. Coupling the blocks independently, each by an optimal automorphism, gives equality. For the second identity, the map that flips every bit of the suffix is an automorphism of the tree, and it turns $A_\ell(Q)$ into $1-A_\ell(Q)$.
\end{proof}

\begin{theorem}\label{thm:half}
For every fixed $\lambda>\frac12$, distinguishing $d(F,G)=0$ from $d(F,G)\ge\frac12-\frac\lambda N$ is $\PS$-complete for pairs of exactly balanced Boolean circuits on $N$ bits. The same holds for polynomial-size $\mathsf{AC}^0[2]$ circuits.
\end{theorem}
\begin{proof}
Membership is Lemma~\ref{lem:basic}(c). For hardness let $F,G$ on $n$ bits be as in Theorem~\ref{thm:main}(i) with $\gamma=\frac14$; padding the tapes with unused bits, we may take $n$ as large as we wish. Put
\[
 \ell=\lceil2\log_2(n+2)\rceil,\qquad P=A_\ell(F),\qquad Q=A_\ell(G),\qquad m=\ell n+2^\ell,
\]
and then
\[
 b=\lceil2\log_2(m+2)\rceil,\qquad q=2^b,\qquad F'=A_b(P),\qquad G'=A_b(Q),\qquad N=bm+q .
\]
If $d(F,G)=0$, Lemma~\ref{lem:amplify} gives $d(P,Q)=0$ and then $d(F',G')=0$. If $d(F,G)\ge\frac14$, it gives $d(P,Q)\ge\frac12(1-\eps)$ with $\eps=(\frac34)^\ell\le(n+2)^{-2\log_2(4/3)}<(n+2)^{-0.83}$, and then
\[
 \frac12-d(F',G')=\frac{(1-d(P,Q))^b}2\le\frac{(1+\eps)^b}{2^{b+1}}=\frac{(1+\eps)^b}{2q}.
\]
Here $q\ge(m+2)^2$ and $b\le2\log_2(m+2)+1$, so $N/q=1+bm/q\to1$, and $b=O(\log n)$, so $(1+\eps)^b\le e^{b\eps}\to1$. Hence $\frac12-d(F',G')\le(1+o(1))/(2N)$, which is at most $\lambda/N$ once $n$ is large enough; by direct evaluation it is at most $0.6/N$ for $n\ge511$. The circuits for $F'$ and $G'$ consist of $\ell b$ copies of the circuits for $F$ and $G$ and two multiplexers; a multiplexer on $2^\ell$ or $2^b$ bits addressed by $\ell$ or $b$ computed bits is a polynomial-size circuit of depth two over the computed bits. So the construction takes polynomial time, and $\mathsf{AC}^0[2]$ inputs give $\mathsf{AC}^0[2]$ outputs.
\end{proof}

The energy test of the overview~\cite{OV}, proved in~\cite[Theorem~4.1]{QUAD}, distinguishes $d=0$ from $d\ge\frac12-\frac1{256N}$ in randomized polynomial time for balanced circuits. So the deficit from $\frac12$ at which the zero test becomes $\PS$-hard is of order $1/N$: easy at $\frac1{256N}$, hard at $\frac\lambda N$ for every $\lambda>\frac12$.

\section{Open problems}\label{sec:open}

\begin{problem}
For a fixed $\gamma>0$, is distinguishing $d=0$ from $d\ge\gamma$ $\PS$-hard for exactly balanced decision trees of logarithmic depth?
\end{problem}
Theorem~\ref{thm:main}(ii) loses a factor proportional to the number of entries, because a tree reads one random entry of the colour. Theorem~\ref{thm:ssat} has distance $1/4$ in its completeness case, because a satisfied clause passes the parity test with probability only $1/2$. A positive answer needs an encoding in which every yes-instance admits an exact tree automorphism and a logarithmic number of queries exposes a constant fraction of the disagreement. Iterated fingerprints (Lemma~\ref{lem:iter}) avoid the loss by reading many bits.

\begin{problem}
Find the smallest $\lambda$ for which distinguishing $d=0$ from $d\ge\frac12-\frac\lambda N$ is $\PS$-hard for balanced circuits. By Theorem~\ref{thm:half} every $\lambda>\frac12$ works, and the problem is in $\BPP$ for $\lambda=\frac1{256}$~\cite[Theorem~4.1]{QUAD}.
\end{problem}

\section*{Use of AI tools}
The author used Claude (Anthropic), a large language model, throughout this work: to develop and write out proofs from the author's notes, to draft and edit the text, to write and run the scripts that check the small cases, and to check the references. The author reviewed every statement and proof and takes full responsibility for the content.

\section*{Conflicts of interest}
The author declares no conflicts of interest.


\begin{thebibliography}{99}\small\setlength{\itemsep}{2pt}
\bibitem{OV} S.~Ben Daniel. Causal distance: comparing randomized computations that must be matched in time. Preprint, December 2026.

\bibitem{QUAD} S.~Ben Daniel. Causal distance for quadratic programs: normal form, exact packing and martingale energy. Preprint, December 2026.

\bibitem{CUB} S.~Ben Daniel. Cubic Boolean programs and the causal distance between computations. Preprint, December 2026.

\bibitem{RANK} S.~Ben Daniel. Causal distance: ranks, cuts, counting and queries. Preprint, December 2026.

\bibitem{MEM} S.~Ben Daniel. Causal distance and the memory of a computation. Preprint, December 2026.

\bibitem{BGHSV} E.~Ben-Sasson, O.~Goldreich, P.~Harsha, M.~Sudan and S.~Vadhan. Robust PCPs of proximity, shorter PCPs, and applications to coding. \emph{SIAM J. Comput.} 36 (2006), 889--974. doi:10.1137/S0097539705446810.

\bibitem{BFHL} K.~Bringmann, N.~Fischer, B.~Haeupler and R.~Latypov. Near-optimal directed low-diameter decompositions. In \emph{Proc.\ ICALP 2025}, LIPIcs 334, 35:1--35:18. doi:10.4230/LIPIcs.ICALP.2025.35.

\bibitem{CFLS} A.~Condon, J.~Feigenbaum, C.~Lund and P.~Shor. Random debaters and the hardness of approximating stochastic functions. \emph{SIAM J. Comput.} 26 (1997), 369--400. doi:10.1137/S0097539793260738.

\bibitem{EX} S.~Ben Daniel. The complexity of robust pricing for a European exchange option. Preprint, December 2026.

\bibitem{MC} S.~Ben Daniel. Limits of Markovian coupling: bases-exchange walks and a hardness theorem. Preprint, December 2026.

\bibitem{Goldreich} O.~Goldreich. Lecture notes on testing graph properties in the bounded-degree graph model. Weizmann Institute, 2016.

\bibitem{GR} O.~Goldreich and D.~Ron. A sublinear bipartiteness tester for bounded degree graphs. \emph{Combinatorica} 19 (1999), 335--373. doi:10.1007/s004930050060.

\bibitem{LMP} M.~Lohrey, S.~Maneth and F.~Peternek. Compressed tree canonization. In \emph{Proc.\ ICALP 2015}, LNCS 9135, 337--349. doi:10.1007/978-3-662-47666-6\_27.

\bibitem{Shamir} A.~Shamir. IP $=$ PSPACE. \emph{J. ACM} 39 (1992), 869--877. doi:10.1145/146585.146609.

\bibitem{Shen} A.~Shen. IP $=$ PSPACE: simplified proof. \emph{J. ACM} 39 (1992), 878--880. doi:10.1145/146585.146613.

\bibitem{VZ} A.~M.~Vershik and P.~B.~Zatitskiy. Combinatorial invariants of metric filtrations and automorphisms; the universal adic graph. \emph{Funct. Anal. Appl.} 52 (2018), 258--269. doi:10.1007/s10688-018-0236-1.

\end{thebibliography}
\end{document}